\documentclass[conference,a4paper,10pt]{IEEEtran}
\IEEEoverridecommandlockouts
\usepackage{cite}
\usepackage{amsmath,amssymb,amsfonts}
\usepackage{algorithmic}
\usepackage{graphicx}
\usepackage{booktabs}
\usepackage{textcomp}
\usepackage{url}
\usepackage{xcolor}
\usepackage[a4paper,top=19mm,bottom=44mm,left=13mm,right=13mm,
  columnsep=6.3mm]{geometry}
\usepackage{balance}
\usepackage{pgfplots}
\usepgfplotslibrary{groupplots}
\usetikzlibrary{decorations.pathmorphing}
\pgfplotsset{compat=1.18}

\usepackage{listings}
\definecolor{lsthdr}{RGB}{25,105,175}   
\definecolor{lstval}{RGB}{28,133,59}    
\lstdefinelanguage{toml}{alsoletter={_}, morecomment=[l]{\#},
  morestring=[b]", morekeywords={true,false}}
\newcommand{\lsthdr}[1]{\textcolor{lsthdr}{#1}}
\usepackage[hidelinks]{hyperref}

\usepackage{glossaries}
\glsdisablehyper
\newacronym{tmr}{TMR}{triple modular redundancy}
\newacronym[
  longplural={single-event effects},
  shortplural={SEEs}
]{see}{SEE}{single-event effect}
\newacronym{seu}{SEU}{single-event upset}
\newacronym{set}{SET}{single-event transient}
\newacronym{soc}{SoC}{system-on-chip}
\newacronym{rtl}{RTL}{register-transfer level}

\def\BibTeX{{\rm B\kern-.05em{\sc i\kern-.025em b}\kern-.08em
    T\kern-.1667em\lower.7ex\hbox{E}\kern-.125emX}}
\begin{document}
\bstctlcite{IEEEauthorcontrol}

\newif\ifreviewmode
\reviewmodefalse

\title{
TMRX: An Automated Triple Modular Redundancy eXpansion Framework
\ifreviewmode
\else
\thanks{\textsuperscript{*} The first two authors contributed equally to this work.}
\fi
}

\ifreviewmode
\author{\emph{Hidden for double-blind review purposes.}}
\else

\author{
\IEEEauthorblockN{
Felix Niederer\textsuperscript{1,*},
Chen Wu\textsuperscript{1,*},
Michael Rogenmoser\textsuperscript{1},
Philippe Sauter\textsuperscript{1},
Angelo Garofalo\textsuperscript{1,2},
Luca Benini\textsuperscript{1,2}
}
\IEEEauthorblockA{
\textsuperscript{1}\textit{ETH Zürich, Zürich, Switzerland}, 
\textsuperscript{2}\textit{Università di Bologna}, Bologna, Italy \\
fniederer@student.ethz.ch, \{chenwu, michaero, phsauter, agarofalo, lbenini\}@iis.ee.ethz.ch
}
}
\fi




\maketitle

\begin{abstract}
\Gls{tmr} is widely used to harden hardware against \glspl{see} in
safety-critical domains. However, applying it to a complete \gls{soc} raises
two challenges. Different modules require \gls{tmr} at different
granularities, from logic-level replication to the replication of entire macros, which makes
manual insertion labor-intensive and error-prone. Moreover, synthesis merges
the functionally equivalent replicas unless constraints are added, which
degrade optimization quality. Existing automation tools at the \gls{rtl} rely
on source-code directives and still require such synthesis constraints, while
the built-in \gls{tmr} of commercial synthesis tools targets registers only,
which leaves combinational logic unprotected. To close this gap, we present TMRX,
an open-source Yosys plugin for selective, netlist-level automated \gls{tmr}
insertion. TMRX inserts redundancy after logic optimization, preserving the
replicas without constraints while retaining unrestricted logic optimization
of the unprotected design. A hierarchical configuration combines logic-level
\gls{tmr}, module-level \gls{tmr}, and unprotected modules in one design
without source modifications. We formally verify the transformed netlists
against the unprotected designs, and evaluate physical implementation cost
with OpenROAD and fault tolerance with primitive-level fault injection on the
synthesized netlists. On four
standalone modules, TMRX and the state-of-the-art \gls{rtl}-level TMRG 
flow~\cite{kulis2017tmrg} in its most
reliable configuration both mask 100\% of the injected faults at comparable
area and frequency, whereas register-level \gls{tmr} does not protect from 8\% to 23\% of
the faults. On the Croc RISC-V \gls{soc}, TMRX masks 90\% of the faults that
cause failures in the unprotected design, and no residual failure originates
in the replicated logic. On this control-dominated design, post-optimization
insertion also outperforms \gls{rtl}-level insertion in physical design: TMRX
needs a 5.4\% smaller die than TMRG and loses 3.8\% of the baseline frequency
instead of 9.8\%.
\end{abstract}

\glsresetall
\section{Introduction}
\label{sec:introduction}

Hardware reliability is critical in space systems~\cite{iturbe_space_2016},
particle-physics experiments~\cite{andorno_radiation-tolerant_2023}, and
automotive electronics~\cite{iso_26262_2018}.
Soft-error rates rise again at advanced nodes and reduced supply
voltages~\cite{narasimham_scaling_2021}, motivating fault tolerance within
conventional design flows.
Radiation-hardened cells require specialized libraries with large area
overheads~\cite{elash2025design}; architectural redundancy works with
standard cells.
\Gls{tmr} uses three replicas and majority voting to mask faults independently
of the protected logic's function and microarchitecture.
It is applied both uniformly in radiation-hard microcontroller
\glspl{soc}~\cite{walsemann2023strv} and selectively alongside other
protection methods~\cite{relcroc_2026}.

Despite its simple concept, applying \gls{tmr} to a complete \gls{soc} raises
two practical challenges.
First, different modules require \gls{tmr} at different granularities.
Synthesizable logic such as a processor core can be protected at the logic
level, replicating every cell and voting inside the module, so that combinational
logic is covered against \glspl{set}~\cite{dimascio2021opensource} and no
voter is a single point of failure~\cite{bulletproof2006}.
Hard macros and black-box IP have fixed implementations and can only be
replicated as complete blocks with voting at their boundaries, and modules
used only for bring-up, such as a debug interface, may be left unprotected.
Applying these treatments by hand across a module hierarchy, including the
boundaries between protected and unprotected regions, is therefore
labor-intensive and error-prone.
Second, replicas written into the \gls{rtl} are functionally equivalent, so
logic optimization during synthesis tends to merge them back into a single
copy.
Keeping them requires tool-specific constraints, such as don't-touch
attributes or disabled resource sharing, which also block legitimate
optimization and degrade area and timing~\cite{benites2018tmr}.

Existing automation tools reduce the manual effort, but none of them
addresses both challenges.
TMRG~\cite{kulis2017tmrg} transforms \gls{rtl} source before synthesis,
using directives in source comments to specify protection for individual
modules and signals.
Advanced features such as internal state self-recovery still require manual
source changes, and since the replicas are generated at the \gls{rtl},
synthesis constraints are still needed to prevent their merging.
Commercial synthesis tools~\cite{synopsysdcfs2025} integrate \gls{tmr}
insertion into synthesis,
but their built-in automation is limited to register-level \gls{tmr}, leaving
combinational logic unprotected against \glspl{set}, and offers limited
configurability.
Other tools are bound to a specific
frontend~\cite{amornpaisannon2020labs,lee2017tlegup}, to proprietary
flows~\cite{benites2018tmr}, or to FPGAs~\cite{spydrnettmr,tamara2025}
(\autoref{sec:related}).
An open-source flow that inserts \gls{tmr} after logic optimization, without
source changes, and mixes logic-level, module-level, and unprotected modules
across the hierarchy of an ASIC design is still missing.

To close this gap, we present \textit{TMRX}, an
open-source\footnote{\url{https://github.com/Xelef2000/TMRX}} Yosys
plugin~\cite{wolfyosys} for selective netlist-level \gls{tmr} insertion,
driven by a hierarchical configuration file that specifies the protection
policy for each module, without source modifications.
TMRX reads existing SystemVerilog designs through the \texttt{yosys-slang}
frontend~\cite{poviser2026yosys-slang}, integrates with OpenROAD~\cite{ajayi2019openroad}, and is
demonstrated on the complete Croc RISC-V \gls{soc}~\cite{sauter2025croc}.
The contributions of this work are:
\begin{itemize}
  \item \textbf{Open-source netlist-level \gls{tmr} flow:} automated insertion
  after optimization and technology mapping, preserving replicas without
  restricting optimization of the unprotected design.
  \item \textbf{Declarative mixed protection:} hierarchical policies and
  local overrides combine logic-level \gls{tmr} with replicated voters,
  module-level \gls{tmr}, and unprotected modules without \gls{rtl} edits.
  \item \textbf{Full-\gls{soc} application:} to our knowledge, the first
  open-source netlist-level \gls{tmr} flow physically implemented on a
  complete \gls{soc}, Croc.
  \item \textbf{Implementation and fault-tolerance evaluation:} formal
  equivalence, physical implementation, and million-scale fault injection
  against TMRG in its most reliable configuration and commercial
  register-level \gls{tmr}. TMRX matches TMRG's standalone fault masking
  at comparable cost, with a smaller die and lower frequency loss on Croc.
\end{itemize}

\section{Background}
\label{sec:background}

\subsection{Single-Event Effects}

\Glspl{see} are disturbances in circuit behavior caused by a single ionizing
particle depositing charge at a sensitive circuit
node~\cite{baumann_radiation-induced_2005}.
A \gls{seu} is a bit flip in a storage element, such as a flip-flop or an
SRAM cell, which persists until the element is overwritten.
A \acrfull{set} is a short-lived voltage pulse at the output of a
combinational gate, which becomes an error once a downstream flip-flop
latches it~\cite{dimascio2021opensource}.
Masking \glspl{seu} therefore requires redundant storage elements, whereas
masking \glspl{set} additionally requires redundant combinational logic.

\subsection{Triple Modular Redundancy}
\begin{figure}[!t]
  \centering
  \begin{minipage}[t]{0.36\linewidth}
    \centering
    \begin{minipage}[c][3.1cm][c]{\linewidth}
      \centering
      \includegraphics[width=0.92\linewidth]{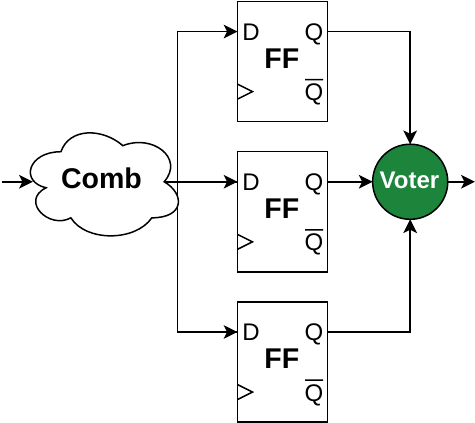}
    \end{minipage}
    \par\scriptsize (a) Register-level TMR
  \end{minipage}\hfill
  \begin{minipage}[t]{0.36\linewidth}
    \centering
    \begin{minipage}[c][3.1cm][c]{\linewidth}
      \centering
      \includegraphics[width=0.92\linewidth]{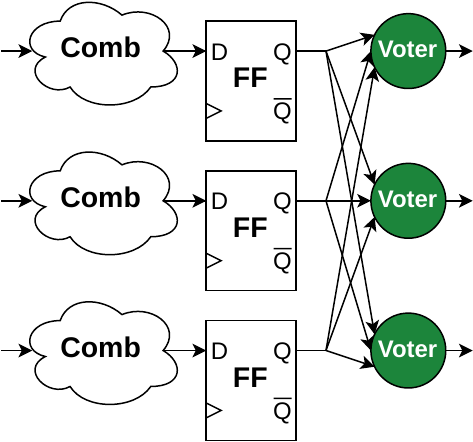}
    \end{minipage}
    \par\scriptsize (b) Full TMR
  \end{minipage}\hfill
  \begin{minipage}[t]{0.26\linewidth}
    \centering
    \begin{minipage}[c][3.1cm][c]{\linewidth}
      \centering
      \includegraphics[width=\linewidth]{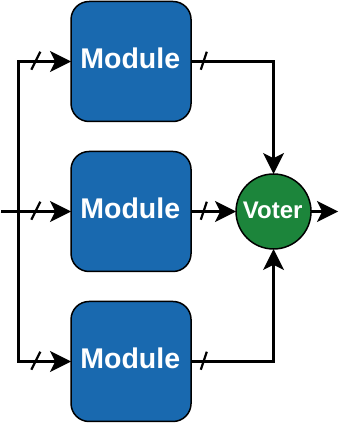}
    \end{minipage}
    \par\scriptsize (c) Module-level TMR
  \end{minipage}
  \setlength{\belowcaptionskip}{0.6\baselineskip}
  \caption{\glsentryshort{tmr} variants. (a), (b): logic-level
  \glsentryshort{tmr} with register-level and full scope, respectively.
  (c): module-level \glsentryshort{tmr}.}
  \label{fig:tmr-modes}
  \vspace{-13pt}
\end{figure}

\Gls{tmr} masks any fault confined to one of three replicas through majority
voting, as long as the voter itself is not a shared single point of failure.
\autoref{fig:tmr-modes} shows the forms of \gls{tmr} used in this work.
They come in two granularities, which differ in the unit that is replicated
and voted.
\emph{Logic-level \gls{tmr}} replicates the individual cells inside a module
and votes between them.
\emph{Module-level \gls{tmr}} (\autoref{fig:tmr-modes}(c)) leaves the module
intact and replicates it as a whole, voting only its outputs, which suits
hard macros and black-box IP but does not correct a corrupted state inside a
replica.
Logic-level \gls{tmr} further has two scopes: the \emph{register-level} scope
(\autoref{fig:tmr-modes}(a)) replicates only the flip-flops and leaves the
combinational logic exposed to \glspl{set}, whereas the \emph{full} scope
(\autoref{fig:tmr-modes}(b)) replicates all cells including the voters.
Where the voters are placed, for example after every flip-flop or only at
module boundaries, is a configuration choice independent of this
classification.

\subsection{Yosys Synthesis Flow}
\label{bg:yosys}

\begin{figure}[t]
  \centering
  \includegraphics[width=\linewidth]{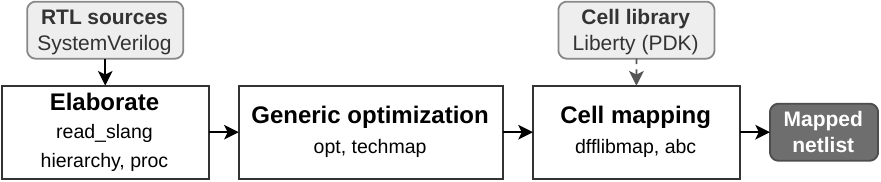}
  \caption{Baseline Yosys synthesis flow. Each box is a stage, shown with
  the passes that implement it. Light gray: inputs, dark gray: output.}
  \label{fig:yosys-flow}
  \vspace{-13pt}
\end{figure}

Yosys~\cite{wolfyosys} is an open-source synthesis framework.
It organizes synthesis as a script of \emph{passes}, each a command that
analyzes or transforms the hierarchical netlist of the design.

\autoref{fig:yosys-flow} shows the baseline flow used in this work, which
has three stages.
\emph{Elaboration} turns the source into a netlist.
A frontend reads the \gls{rtl}, here
\texttt{yosys-slang}~\cite{poviser2026yosys-slang} for SystemVerilog, and the
\texttt{hierarchy} and \texttt{proc} passes resolve the module hierarchy and
lower behavioral processes.
All later passes are independent of the frontend, so other frontends apply
equally.
\emph{Generic optimization} is technology-independent: \texttt{opt} and
related passes simplify the netlist, and \texttt{techmap} reduces it to
generic gate-level cells.
\emph{Cell mapping} binds these cells to the target library described in a
Liberty file: \texttt{dfflibmap} maps the flip-flops, and
ABC~\cite{brayton2010abc} optimizes and maps the combinational logic.
Modules without an implementation, such as hard macros, remain black-box
instances throughout.
Plugins can add passes to this flow without modifying Yosys itself.

\subsection{Croc Reference SoC}\label{bg:croc}

\begin{figure}[t]
    \centering
    \includegraphics[width=0.9\linewidth]{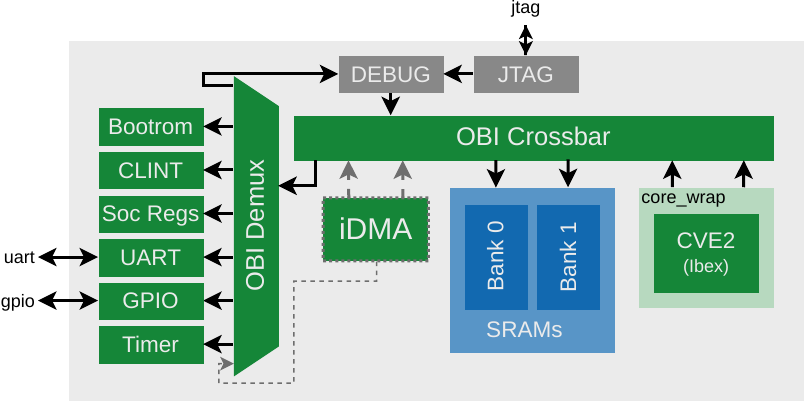}
    \caption{Croc \glsentryshort{soc} with the protection evaluated in this
    work. Green: logic-level \glsentryshort{tmr}, blue: module-level
    \glsentryshort{tmr}, gray: unprotected.}
    \label{fig:croc-architecture}
    \vspace{-13pt}
\end{figure}

Croc~\cite{sauter2025croc}, shown in \autoref{fig:croc-architecture}, is an
open-source RISC-V microcontroller \gls{soc}.
A CVE2 core and a debug module with a JTAG interface access two SRAM banks
through an OBI crossbar and, through a demultiplexer, the peripherals.
Croc thus combines, in one hierarchy, the kinds of modules that call for
different \gls{tmr} treatments: synthesizable logic in the core,
interconnect, and peripherals, SRAM hard macros, a debug subsystem used only
for bring-up, and timing-sensitive infrastructure such as reset generators,
synchronizers, and clock cells.
The colors in \autoref{fig:croc-architecture} show the protection applied in
the evaluation, which \autoref{sec:eval-setup} details.

\section{Architecture}
\label{sec:architecture}

TMRX is a dynamically loadable Yosys plugin that consists of two passes and
is driven by a configuration file.
It requires no change to Yosys or to the source \gls{rtl}.

\subsection{Integration into the Baseline Synthesis Flow}
\label{sec:tmrx-flow}

\begin{figure}[t]
    \centering
    \includegraphics[width=\linewidth]{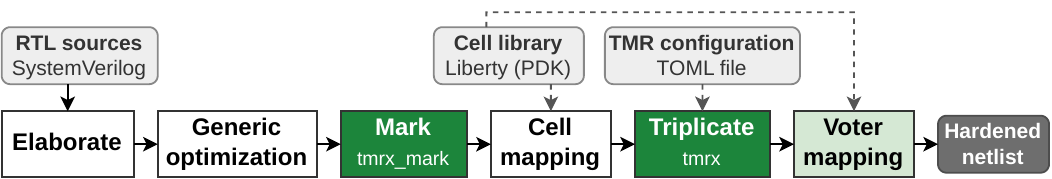}
    \caption{TMRX synthesis flow. White: baseline stages of
    \autoref{fig:yosys-flow}, dark green: stages added by TMRX, light green:
    mapping of the inserted voters.}
    \label{fig:tmrx-flow}
    \vspace{-13pt}
\end{figure}

\autoref{fig:tmrx-flow} shows how TMRX extends the baseline flow of
\autoref{fig:yosys-flow} with two passes: \texttt{tmrx\_mark} and \texttt{tmrx}.

The \texttt{tmrx} pass applies the transformation described in
\autoref{sec:tmrx-transformation}.
Running it only after cell mapping is the central design decision of TMRX.
Replicas inserted any earlier would pass through generic optimization and
ABC, which merge cells that compute the same function of the same inputs and
would thus remove them.
After cell mapping, however, the design consists of library cells that
Yosys treats as opaque, so replicas created then are not touched by any later
pass.
TMRX thus needs no constraints to keep its replicas, and the design is
optimized without restriction before replication.

The \texttt{tmrx\_mark} pass preserves two kinds of information that
\texttt{tmrx} needs but that cell mapping erases.
It records which modules are submodules of the design, because
\texttt{tmrx} has to reconnect their ports, whereas in the mapped netlist
library cells appear as module instances as well.
It also records which cells are flip-flops, because \texttt{tmrx} inserts voters
after them, whereas in the mapped netlist a flip-flop is a library cell like
any other.
As later passes can lose the flip-flop record while restructuring a large
netlist, the flip-flop cell types of the library can instead be listed in
the configuration, which does not depend on it.

The inserted voters consist of generic gates, so a second mapping round
binds them to the library.
Unlike the replicas, the voters are still exposed to this round, and the
three voters behind one flip-flop compute the same function of the same
inputs.
To keep them from being merged into a single shared voter, \texttt{tmrx}
inserts each voter as a separate module that Yosys is instructed not to
flatten, so every voter is mapped in isolation.

\subsection{Hierarchical Configuration}
\label{sec:tmrx-config}

\begin{lstlisting}[language=toml, float=t, label={lst:config},
  caption={Excerpt of the Croc configuration. \texttt{LogicTMR}: logic-level
  full \glsentryshort{tmr}, \texttt{FullModuleTMR}: module-level
  \glsentryshort{tmr}.}]
(*@\lsthdr{[global]}@*)                # global scope: all modules
tmr_mode = "LogicTMR"
preserve_module_ports = false
(*@\lsthdr{[global.logic]}@*)
insert_voter_after_ff = true
ff_cells = ["sg13g2_dfrbpq_1"]

(*@\lsthdr{[group.jtag\_debug]}@*)      # group scope: debug subsystem
tmr_mode = "None"
(*@\lsthdr{[module.dm\_top]}@*)         # module joins the group
groups = ["jtag_debug"]

(*@\lsthdr{[module.tc\_sram\_impl]}@*)   # module scope: SRAM macros
tmr_mode = "FullModuleTMR"
\end{lstlisting}

The user describes the intended protection in a \gls{tmr} configuration
file.
It assigns each module a \emph{policy}, which selects the granularity of
the module (logic-level \gls{tmr} with full scope, module-level \gls{tmr}, or
none) and sets the options of the transformation described in
\autoref{sec:tmrx-transformation}: where voters are placed, whether the ports
of the module are triplicated, and how clock, reset, and error reporting are
handled.

\autoref{lst:config} shows an excerpt of the configuration used for Croc.
In general, the configuration is hierarchical: the policy of a module is
resolved along a chain of scopes from broad to narrow.
In order of increasing priority, these scopes are the built-in defaults, the
global settings, the settings of a group of modules, and the settings of a
single module or of one elaborated variant of a parametrized module.
A setting that a narrower scope leaves open is inherited from the broader
one, so a configuration states only the exceptions.
Modules without an accessible implementation, such as black boxes and
memories, default to module-level \gls{tmr}.

In this configuration, the global scope makes logic-level \gls{tmr} with voters
after every flip-flop and triplicated ports the default for all modules, and
names the flip-flop cell of the library.
A group leaves the modules of the debug subsystem unprotected, and the
module scope overrides the default for the SRAM macros, which use
module-level \gls{tmr}.
A few entries thus suffice to protect a complete \gls{soc}.

\subsection{Netlist Transformation}
\label{sec:tmrx-transformation}

\begin{figure}[t]
    \centering
    \includegraphics[width=\linewidth]{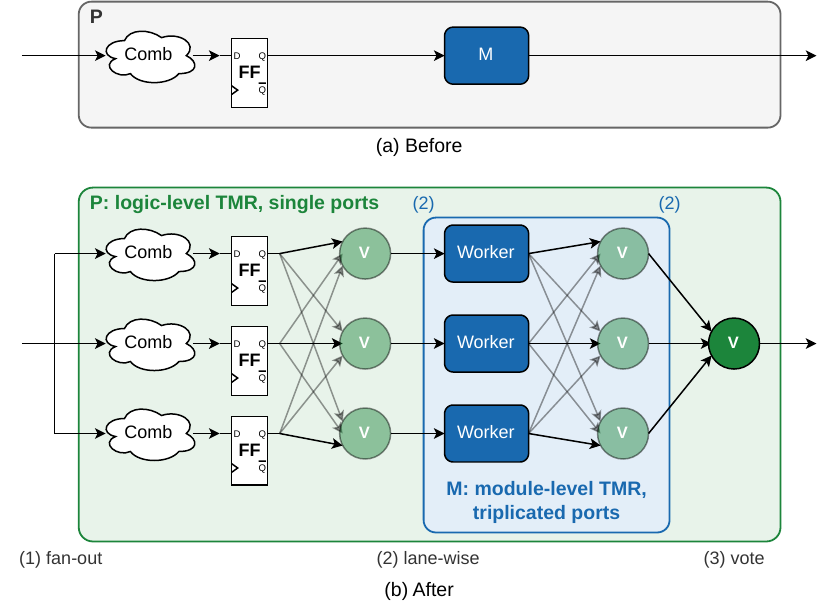}
    \caption{Module P instantiates module M: (a) before and (b)
    after the transformation with a logic-level policy for P and a
    module-level policy for M. P keeps single ports because its parent is
    unprotected, whereas the ports of M are triplicated. Light voters and
    wires are optional. (1) to (3): boundary kinds.}
    \label{fig:tmrx-transform}
\vspace{-19pt}

\end{figure}

The \texttt{tmrx} pass processes the design hierarchy bottom-up and
transforms each module according to its policy.
\autoref{fig:tmrx-transform} shows an example in which a module P with a
logic-level policy instantiates a module M with a module-level policy.

For logic-level \gls{tmr}, TMRX currently implements only the full scope,
since the goal is to mask \glspl{set} as well as \glspl{seu}.
\texttt{tmrx} replicates every cell and wire of P into three domains.
By default, three voters follow each flip-flop, each reading all three
domains and driving one of them, so no voter is shared by the domains, and a
fault is voted out right after the next flip-flop instead of propagating
through the module.
The policy can omit these voters, which saves their area but defers the
voting to the enclosing boundary.

For module-level \gls{tmr}, \texttt{tmrx} leaves M itself untouched and
replaces it with a wrapper of the same name that contains three copies, the
workers, so the parent needs no change.
This granularity suits hard macros and modules whose structure has to be
preserved, such as synchronizers and reset generators, where a voter between
the flip-flops of the synchronizer chain would defeat its purpose.
By default, three voters follow the outputs of the workers and mask a fault
inside one of them.
The policy can add voters at their inputs, so that a fault in the preceding
logic is corrected before it enters them, or omit all voters, which again
defers the voting to the enclosing boundary.

Policies can be mixed across the design hierarchy because \texttt{tmrx}
adapts the boundaries between modules.
By default, the ports of a transformed module are triplicated, so the three
domains enter and leave it separately (2), as for M.
No voter is shared between them, and the protected region extends across
module boundaries.
Single ports are selected only where the protected region ends, as for P,
whose parent is unprotected: an incoming signal is fanned out to the three
domains (1), and the three outgoing signals are voted into one (3).
Fan-out and output voting thus occur only at this border, and this last
voter is an unavoidable single point of failure.

Clock and reset are shared by the three domains by default.
Triplicating them yields three clock trees that clock-tree synthesis has to
balance against each other, since the voters form timing paths between the
domains.
The policy can nevertheless triplicate them for a module.
Finally, every voter reports whether its inputs disagree, and \texttt{tmrx}
combines these signals into one output that exposes masked faults.

\section{Evaluation}
\label{sec:evaluation}


\subsection{Setup}
\label{sec:eval-setup}

\paragraph{Baselines}
We compare TMRX with two baselines that represent the state-of-the-art in
automated \gls{tmr} insertion (\autoref{tab:flows}): \emph{TMRG}, the most
configurable open-source \gls{rtl}-level tool (\autoref{sec:related}), and
\emph{commercial register-level \gls{tmr}}, built into a state-of-the-art
commercial synthesis tool.
As this tool supports only the register-level scope, it serves as a reference
point and not as a like-for-like competitor.
Each flow uses the most reliable configuration it offers.
For TMRG, the replicas are preserved with the synthesis constraints that its
documentation recommends~\cite{tmrgimplementation}, which keep the nets at the
voters and fan-outs untouched, expressed in Yosys syntax.
As the two synthesizers optimize differently, every overhead is reported
relative to the unprotected reference of the same synthesizer.

\begin{table}[!t]
\caption{Evaluated flows. All start from the same \glsentryshort{rtl}.}
\label{tab:flows}
\vspace{-7pt}
\centering
\scriptsize
\setlength{\tabcolsep}{2.5pt}
\begin{tabular}{@{}llll@{}}
  \toprule
  Flow & Synthesizer & \glsentryshort{tmr} insertion & Scope \\
  \midrule
  Yosys plain & Yosys & none & \\
  Commercial plain & commercial & none & \\
  Commercial register-level \glsentryshort{tmr}\textsuperscript{a} & commercial & during synthesis & register-level \\
  TMRG & Yosys & \glsentryshort{rtl}, before synthesis & full \\
  TMRX & Yosys & netlist, after cell mapping & full \\
  \bottomrule
\end{tabular}
\par\vspace{1pt}
\textsuperscript{a}The tool supports register-level \glsentryshort{tmr} only, not full or module-level \glsentryshort{tmr}.
\vspace{-13pt}
\end{table}

\paragraph{Designs}
We first evaluate four standalone modules under uniform protection:
1) \emph{Counter-16} and 2) \emph{Counter-32}, enabled synchronous counters
of 16 and 32 bits, respectively; 3) \emph{FIFO}, an 8-bit-wide, 16-entry synchronous FIFO,
and 4) \emph{SPI}, an 8-bit SPI master with a control-oriented state machine.
Each flow of \autoref{tab:flows} produces one \emph{variant} of a design.
Croc (\autoref{bg:croc}) then shows whether the flow scales to a complete
\gls{soc}. Its configuration, shown in \autoref{fig:croc-architecture},
applies logic-level \gls{tmr} by default, module-level \gls{tmr} to the SRAM macros,
reset generators, synchronizers, and FIFOs, and no protection for the debug
subsystem, the clock cells, and the remaining clock-domain-crossing
primitives.
All variants share the Croc wrapper and observation points, but the borders
of the protected regions differ slightly between TMRG and TMRX, because TMRX
configures protection per module and the existing TMRG implementation per
signal.

\paragraph{Physical implementation}
The Yosys-based flows use Yosys v0.60. All variants are placed and routed
using OpenROAD 26Q2, targeting the IHP SG13G2 130-nm technology in its typical
corner (1.2\,V, 25\,\textdegree C); Croc uses the flow of its
project~\cite{sauter2025croc}.
An implementation is legal if it routes without design-rule violations and
closes setup timing.
We report:
\begin{itemize}
  \item \emph{Area overhead:} the increase, relative to the matching
  unprotected baseline, of the smallest area that yields a legal
  implementation at a relaxed clock period of 100\,ns. It refers to the core
  area for the standalone modules and to the die area, with pad ring and SRAM
  macros, for Croc.
  \item \emph{Frequency degradation:} the decrease in maximum frequency
  relative to the matching unprotected baseline. To find it, all variants of
  a design are implemented on the same area, chosen large enough not to
  constrain any of them, while the clock period is
  tightened in steps of 0.05\,ns for the standalone modules and 0.1\,ns for
  Croc until the implementation is no longer legal. For Croc, the constraint
  is tightened on the routed database.
\end{itemize}

\begin{table}[!t]
\centering
\caption{Standalone modules: area overhead / frequency degradation.}
\label{tab:standalone-implementation}
\vspace{-7pt}
\scriptsize
\setlength{\tabcolsep}{3pt}
\begin{tabular}{lccc}
  \toprule
  Module & \shortstack{Commercial\\register-level \glsentryshort{tmr}} & TMRG & TMRX \\
  \midrule
  Counter-16 & $+$178.0\% / $-$9.3\%  & $+$404.9\% / $-$22.7\% & $+$397.0\% / $-$21.7\% \\
  Counter-32 & $+$186.2\% / $-$38.2\% & $+$432.3\% / $-$15.4\% & $+$422.5\% / $-$29.6\% \\
  FIFO       & $+$158.2\% / $-$21.2\% & $+$351.0\% / $-$48.1\% & $+$363.5\% / $-$50.9\% \\
  SPI        & $+$193.5\% / $-$22.0\% & $+$436.3\% / $-$41.6\% & $+$436.3\% / $-$23.3\% \\
  \midrule
  Average    & $+$179.0\% / $-$22.7\% & $+$406.1\% / $-$31.9\% & $+$404.8\% / $-$31.4\% \\
  \bottomrule
  \end{tabular}
\vspace{-5pt}
\end{table}

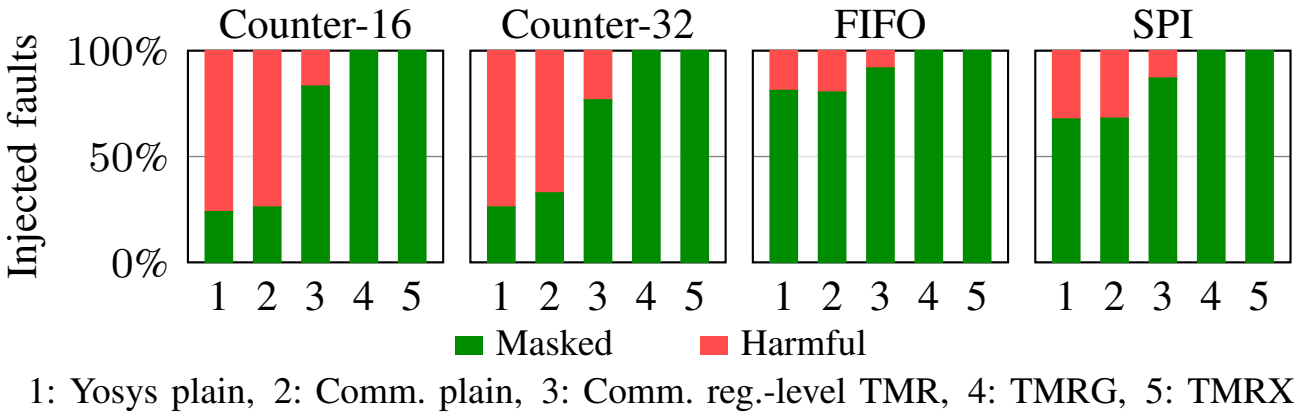
\begin{figure}[!t]
\centering
\makebox[\linewidth][l]{%
\begin{tikzpicture}
\begin{groupplot}[
  group style={group size=4 by 1, horizontal sep=0.18cm},
  width=0.19\columnwidth, height=1.4cm, scale only axis,
  /pgf/bar width=5pt, enlarge x limits=0.16,
  ybar stacked, ymin=0, ymax=100, ytick={0,50,100},
  yticklabel={\pgfmathprintnumber{\tick}\%},
  symbolic x coords={Yosys,CommPlain,CommTMR,TMRG,TMRX},
  xtick={Yosys,CommPlain,CommTMR,TMRG,TMRX}, xticklabels={1,2,3,4,5},
  tick label style={font=\footnotesize},
  xticklabel style={font=\footnotesize},
  grid=major, grid style={gray!20},
  title style={font=\footnotesize, at={(0.5,1.00)}, anchor=south,
    yshift=-4pt, inner sep=0pt},
]
\nextgroupplot[title={Counter-16}, ylabel={Injected faults},
  ylabel style={font=\footnotesize, yshift=-3pt}]
\addplot+[fill=green!55!black,draw=green!55!black] coordinates {(Yosys,23.77) (CommPlain,25.98) (CommTMR,83.10) (TMRG,100.00) (TMRX,100.00)};
\addplot+[fill=red!70,draw=red!70] coordinates {(Yosys,76.23) (CommPlain,74.02) (CommTMR,16.90) (TMRG,0.00) (TMRX,0.00)};
\nextgroupplot[title={Counter-32}, yticklabels=\empty]
\addplot+[fill=green!55!black,draw=green!55!black] coordinates {(Yosys,25.98) (CommPlain,32.66) (CommTMR,76.61) (TMRG,100.00) (TMRX,100.00)};
\addplot+[fill=red!70,draw=red!70] coordinates {(Yosys,74.02) (CommPlain,67.34) (CommTMR,23.39) (TMRG,0.00) (TMRX,0.00)};
\nextgroupplot[title={FIFO}, yticklabels=\empty]
\addplot+[fill=green!55!black,draw=green!55!black] coordinates {(Yosys,81.03) (CommPlain,80.26) (CommTMR,91.66) (TMRG,100.00) (TMRX,100.00)};
\addplot+[fill=red!70,draw=red!70] coordinates {(Yosys,18.97) (CommPlain,19.74) (CommTMR,8.34) (TMRG,0.00) (TMRX,0.00)};
\nextgroupplot[title={SPI}, yticklabels=\empty]
\addplot+[fill=green!55!black,draw=green!55!black] coordinates {(Yosys,67.57) (CommPlain,67.93) (CommTMR,86.90) (TMRG,100.00) (TMRX,100.00)};
\addplot+[fill=red!70,draw=red!70] coordinates {(Yosys,32.43) (CommPlain,32.07) (CommTMR,13.10) (TMRG,0.00) (TMRX,0.00)};
\end{groupplot}
\end{tikzpicture}%
}
\par\vspace{-3pt}
{\scriptsize
\tikz\fill[green!55!black] (0,0) rectangle (0.18,0.12);\ Masked
\qquad
\tikz\fill[red!70] (0,0) rectangle (0.18,0.12);\ Harmful
\par\vspace{1pt}
1: Yosys plain,\enspace 2: Comm. plain,\enspace 3: Comm. reg.-level \glsentryshort{tmr},\enspace 4: TMRG,\enspace 5: TMRX
\par}
\caption{Fault-injection outcomes for the standalone modules. Masked: the
fault never becomes an observable error. Harmful: it does.}
\label{fig:standalone-fault-outcomes}
\vspace{-13pt}
\end{figure}

\paragraph{Fault injection}
Fault tolerance is evaluated on the synthesized netlists with
Synopsys\textregistered{} VC Z01X\texttrademark{}-2025.06, a commercial
concurrent fault simulator.
The OpenROAD flow buffers and resizes cells but has no step that merges
functionally equivalent logic, so the replicas persist through physical
implementation.
Each campaign simulates the netlist once fault-free as a reference, and then
with a single injected fault per run, comparing the observed signals with the
reference in every cycle.
The standalone modules are driven by random stimulus, and Croc runs the
workload of~\cite{relcroc_2026}: UART transmission, GPIO activity, a timer
interrupt, and a checked CoreMark\textregistered{} iteration.
\emph{Fault model.} Each injection flips the output of one netlist primitive
across a clock edge. As primitives comprise combinational and sequential
cells, the campaigns cover \glspl{set} as well as \glspl{seu}. All primitives
are fault sites, including the voters.
For Croc, the unprotected debug subsystem, the behavioral SRAM arrays, and the
boot and memory-initialization phases are excluded.
\emph{Outcome classification.} An injection is \emph{masked} if all observed
signals match the reference throughout the simulation, that is, if the fault
never becomes an observable error, and \emph{harmful} otherwise.
For Croc, the observed signals are the output pins, the application return
register, and the core exception indicator.
For the standalone modules, they are the functional outputs, which the
testbench votes for the protected variants, so this last voter is not a fault
site.
\emph{Sampling.} We sample fault sites and injection times at a
99\% confidence level with a 0.1\% margin of error, which yields 0.15 to
1.39~million injections per variant for the standalone modules and about
1.66~million for Croc.

\subsection{Standalone Modules}
\label{sec:eval-standalone}

\begin{table}[!t]
\centering
\caption{Implementation results for Croc.}
\label{tab:croc-implementation}
\vspace{-7pt}
\scriptsize
\setlength{\tabcolsep}{2pt}
\begin{tabular*}{\columnwidth}{@{\extracolsep{\fill}}lrrrrr@{}}
  \toprule
  Flow & Cells & \shortstack{Die area\\{[mm$^2$]}} & \shortstack{Area\\overhead} & \shortstack{Freq.\\{[MHz]}} & \shortstack{Freq.\\degradation} \\
  \midrule
  Yosys plain & 30,240 & 3.31 & & 117.4 & \\
  Commercial plain & 29,368 & 3.24 & & 134.2 & \\
  Comm. register-level \glsentryshort{tmr} & 63,754 & 9.00 & $+$177.8\% & 107.4 & $-$20.0\% \\
  TMRG & 99,081 & 10.69 & $+$222.8\% & 105.9 & $-$9.8\% \\
  TMRX & 78,625 & 10.11 & $+$205.3\% & 113.0 & $-$3.8\% \\
  \bottomrule
\end{tabular*}
\vspace{-5pt}
\end{table}

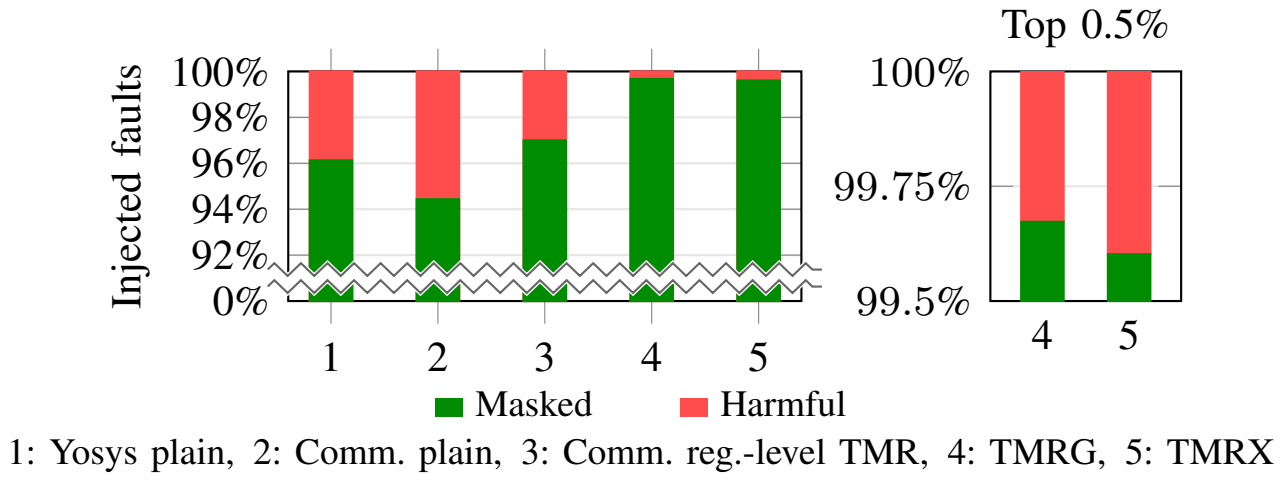
\begin{figure}[!t]
\centering
\begin{tikzpicture}
\begin{axis}[
  name=main, clip=false,
  width=0.56\columnwidth, height=3.1cm,
  ybar, bar width=8pt, bar shift=0pt, ymin=0, ymax=100,
  ytick={0,20,40,60,80,100},
  yticklabels={0\%,92\%,94\%,96\%,98\%,100\%},
  symbolic x coords={Yosys,CommPlain,CommTMR,TMRG,TMRX},
  xtick={Yosys,CommPlain,CommTMR,TMRG,TMRX}, xticklabels={1,2,3,4,5},
  ylabel={Injected faults}, ylabel style={font=\footnotesize, yshift=-3pt},
  tick label style={font=\footnotesize},
  ymajorgrids, grid style={gray!20},
]
\addplot[fill=red!70,draw=red!70] coordinates {(Yosys,100) (CommPlain,100) (CommTMR,100) (TMRG,100) (TMRX,100)};
\addplot[fill=green!55!black,draw=green!55!black] coordinates {(Yosys,61.2798) (CommPlain,44.3487) (CommTMR,69.9626) (TMRG,96.7253) (TMRX,96.0191)};
\draw[white, line width=3.2pt, decorate,
  decoration={zigzag, segment length=5pt, amplitude=1.2pt}]
  (rel axis cs:-0.04,0.10) -- (rel axis cs:1.04,0.10);
\draw[black!60, line width=0.4pt, decorate, yshift=1.6pt,
  decoration={zigzag, segment length=5pt, amplitude=1.2pt}]
  (rel axis cs:-0.04,0.10) -- (rel axis cs:1.04,0.10);
\draw[black!60, line width=0.4pt, decorate, yshift=-1.6pt,
  decoration={zigzag, segment length=5pt, amplitude=1.2pt}]
  (rel axis cs:-0.04,0.10) -- (rel axis cs:1.04,0.10);
\end{axis}
\begin{axis}[
  at={(main.south east)}, anchor=south west, xshift=1.25cm,
  width=0.32\columnwidth, height=3.1cm,
  ybar stacked, bar width=8pt,
  ymin=99.5, ymax=100, ytick={99.5,99.75,100},
  yticklabel={\pgfmathprintnumber[fixed,precision=2]{\tick}\%},
  scaled y ticks=false,
  symbolic x coords={TMRG,TMRX}, xtick=data, xticklabels={4,5},
  enlarge x limits=0.6,
  tick label style={font=\footnotesize},
  grid=major, grid style={gray!20},
  title={Top 0.5\%}, title style={font=\footnotesize, yshift=-5pt},
]
\addplot+[fill=green!55!black,draw=green!55!black] coordinates {(TMRG,99.672533) (TMRX,99.601909)};
\addplot+[fill=red!70,draw=red!70] coordinates {(TMRG,0.327467) (TMRX,0.398091)};
\end{axis}
\end{tikzpicture}
\par\vspace{-3pt}
{\scriptsize
\tikz\fill[green!55!black] (0,0) rectangle (0.18,0.12);\ Masked
\qquad
\tikz\fill[red!70] (0,0) rectangle (0.18,0.12);\ Harmful
\par\vspace{1pt}
1: Yosys plain,\enspace 2: Comm. plain,\enspace 3: Comm. reg.-level \glsentryshort{tmr},\enspace 4: TMRG,\enspace 5: TMRX
\par}
\caption{Fault-injection outcomes for Croc. Right: top 0.5\% of bars 4 and 5.}
\label{fig:croc-fault-outcomes}
\vspace{-13pt}
\end{figure}

{\def\RelatedWorkTableOnly{}
%
%
\ifdefined\RelatedWorkTableOnly

\newcommand{\rwy}{\checkmark}
\newcommand{\rwn}{$\times$}
\newcommand{\rwp}{$\circ$}
\newcommand{\rwg}{\textcolor{green!55!black}{\checkmark}}
\newcommand{\rwf}[1]{\textsuperscript{#1}}
\begin{table*}[!t]
  \setcounter{table}{4}
  \caption{Comparison of automated \glsentryshort{tmr} insertion tools.
  \checkmark: supported, $\circ$: partial, $\times$: not supported, --: not
  reported.}
  \vspace{-7pt}
  \label{tab:related}
  \centering
  \scriptsize
  \setlength{\tabcolsep}{5pt}
  \begin{tabular}{@{}llccccccc@{}}
    \toprule
    Tool & Insertion level
      & \shortstack{Frontend-\\independent} & \shortstack{No synthesis\\constraints}
      & \shortstack{Logic and voters\\replicated} & \shortstack{Mixed \glsentryshort{tmr}\\granularities}
      & \shortstack{Open\\source} & \shortstack{ASIC\\flow}
      & \shortstack{Full-\glsentryshort{soc}\\demonstration} \\
    \midrule
    TLegUp~\cite{lee2017tlegup} & HLS (LLVM IR) & \rwn & \rwn & \rwp\rwf{a} & \rwn & -- & \rwn & \rwn \\
    LABS~\cite{amornpaisannon2020labs} & FIRRTL & \rwn & \rwn & \rwp\rwf{b} & \rwp & \rwy & \rwy & \rwn \\
    TMRG~\cite{kulis2017tmrg} & Verilog source & \rwn & \rwn & \rwy & \rwp\rwf{c} & \rwy & \rwy & \rwy \\
    Commercial synthesis~\cite{synopsysdcfs2025} & netlist & \rwy & -- & \rwn\rwf{d} & \rwn & \rwn & \rwy & -- \\
    Benites et al.~\cite{benites2018tmr} & netlist & \rwy & \rwy & \rwy & \rwp\rwf{e} & \rwn & \rwy & \rwn \\
    SpyDrNet-TMR~\cite{spydrnettmr} & netlist & \rwy & \rwy & \rwy & \rwp\rwf{f} & \rwy & \rwp\rwf{g} & -- \\
    TaMaRa~\cite{tamara2025} & netlist & \rwy & \rwn\rwf{h} & \rwp\rwf{a} & \rwn & \rwy & \rwp\rwf{g} & \rwn \\
    \textbf{TMRX (this work)} & netlist & \rwg & \rwg & \rwg & \rwg & \rwg & \rwg & \rwg \\
    \bottomrule
  \end{tabular}
  \\[2pt]
  \begin{minipage}{0.8\textwidth}\scriptsize
  \rwf{a}Voter redundancy not reported.
  \rwf{b}Single voter per voting point.
  \rwf{c}Via source directives.
  \rwf{d}Register-level only.
  \rwf{e}One granularity for the whole design.
  \rwf{f}Per cell through a Python API.
  \rwf{g}Only FPGA flows published.
  \rwf{h}Later optimization removes the inserted logic.
  \end{minipage}
\vspace{-13pt}

\end{table*}
\addtocounter{table}{-2}

\else

\section{Related Work}
\label{sec:related}

\autoref{tab:related} compares automated \gls{tmr} insertion tools by
insertion level, synthesis constraints, protection granularity, and availability.

\emph{Insertion before synthesis.}
TLegUp~\cite{lee2017tlegup}, LABS~\cite{amornpaisannon2020labs}, and
TMRG~\cite{kulis2017tmrg} are tied to specific frontends and require
synthesis constraints to preserve replicas; their voters also hinder logic
optimization.
TLegUp hardens C programs through high-level synthesis for FPGAs, rather
than existing \gls{rtl} for ASICs.
LABS transforms FIRRTL but leaves each single voter as a point of failure.
TMRG supports Verilog and part of SystemVerilog, with extensive protection
options selected through per-module source directives; internal state
self-recovery requires additional source changes.
In our evaluation, it matches TMRX on standalone modules but requires a
larger die and loses more frequency on Croc (\autoref{sec:eval-croc}).

\emph{Insertion into the netlist.}
Netlist-level tools are frontend-independent and, after optimization, need
no synthesis constraints.
Commercial synthesis tools~\cite{synopsysdcfs2025} offer register-level
\gls{tmr} only, leaving 8\% to 23\% of injected faults unprotected
(\autoref{sec:eval-standalone}).
Benites~et~al.~\cite{benites2018tmr} apply module-level, register-level,
and full \gls{tmr} with replicated voters to optimized netlists, but use one
granularity for the entire design, proprietary tools, and evaluate only two
matrix-multiplication architectures.
SpyDrNet-TMR~\cite{spydrnettmr} provides replicated voters and per-cell
selection through a Python API; mixed hierarchical policies require
scripting, and published flows target FPGAs.
TaMaRa~\cite{tamara2025} is a Yosys prototype for simple, single-module
circuits that inserts \gls{tmr} before cell mapping, where subsequent
optimization can remove it.

TMRX combines frontend-independent insertion without synthesis constraints
with mixed per-module granularities configured outside the source, in an
open-source ASIC flow demonstrated on a complete \gls{soc}.

\fi
}

For each design, a dedicated SymbiYosys~\cite{symbiyosys} script builds a
miter that drives the original and the TMRX-transformed netlist with the same
arbitrary inputs and asserts equal outputs in every cycle.
Induction (SMTBMC) proves the standalone modules equivalent, and
property-directed reachability (ABC PDR) proves Croc with abstract SRAM
models.

\autoref{fig:standalone-fault-outcomes} shows the fault-injection outcomes.
Commercial register-level \gls{tmr} does not offer protection against 8\% to
23\% of the faults (harmful).
This is expected, because its combinational logic is not replicated and
remains exposed to \glspl{set}.
TMRG and TMRX, in contrast, mask 100\% of the injected faults in all four
modules, including those injected into voters.
For TMRX, this shows that none of the inserted replicas and voters is merged
away by the subsequent voter mapping, although no constraints are used.

\autoref{tab:standalone-implementation} lists the cost of this protection clearly.
As expected, commercial register-level \gls{tmr} is the cheapest because it
replicates only the registers.
Complete protection costs significantly more, and TMRG and TMRX are
comparable: on average,
406.1\% and 31.9\% for TMRG against 404.8\% and 31.4\% for TMRX.
Per module, the two differ most on SPI and Counter-32, in opposite
directions.
On the control-dominated SPI master, TMRX degrades the frequency significantly
less because TMRG synthesizes the design after voters have been inserted into the
state feedback, which hinders state-machine optimization, whereas TMRX
replicates the already optimized netlist.
On the arithmetic-dominated Counter-32, TMRG has the advantage, as
synthesizing the voters together with the long carry path allows both to be
optimized jointly.
Co-optimizing each voter with its adjacent logic in TMRX is future work.

\subsection{Croc SoC}
\label{sec:eval-croc}

\autoref{tab:croc-implementation} lists the implementation results and
\autoref{fig:croc-fault-outcomes} shows the fault-injection results for Croc.
All three protected variants triplicate the SRAM macros to keep their
protection scopes comparable.
As this identical $+200\%$ macro overhead and the unprotected parts make up a
large fraction of the die, the area overheads of TMRG and TMRX drop from about
405\% for the standalone modules to 223\% and 205\%, and the insertion method
matters less for the die area.
On Croc, post-optimization insertion outperforms \gls{rtl}-level insertion:
TMRX needs 20.6\% fewer cells and a 5.4\% smaller die than TMRG, and degrades
the frequency by 3.8\% instead of 9.8\%.
As for SPI, the reason is that Croc is dominated by control logic, which
TMRX optimizes before voters interrupt its state feedback, whereas TMRG
synthesizes it with the voters in place.

In the fault injection, relative to the unprotected reference of its
synthesizer, commercial
register-level \gls{tmr} reduces the harmful faults by 46\%, from 5.565\% to
3.004\%, whereas TMRG and TMRX reduce them by 92\% and 90\%, from 3.872\% to
0.327\% and 0.398\%.
What remains marks the border of the protected region, whose voters, unlike for the standalone modules, are
part of the design and thus fault sites.
For both TMRG and TMRX, the site audit places the harmful injections
exclusively outside the replicated logic, including at the voters on the
border of the protected region.
The slightly higher count of TMRX is consistent with the different borders of
the two protected regions (\autoref{sec:eval-setup}).

\subsection{Runtime}
\label{sec:eval-runtime}

\begin{table}[!t]
\caption{Synthesis runtime for Croc.}
\label{tab:croc-synthesis-runtime}
\vspace{-7pt}
\centering
\scriptsize
\begin{tabular}{@{}lrr@{}}
\toprule
Flow & Runtime [s] & Increase \\
\midrule
Yosys plain & 186 & \\
Commercial plain & 221 & \\
Comm. register-level \glsentryshort{tmr} & 283 & $+$28\% \\
TMRG (51\,s transformation, 462\,s synthesis) & 513 & $+$176\% \\
TMRX & 352 & $+$89\% \\
\bottomrule
\end{tabular}
\vspace{-13pt}

\end{table}
\setcounter{table}{5}
We measure the
synthesis runtime of all flows for Croc on an AMD Ryzen~9 9900X with 64\,GB
of memory (\autoref{tab:croc-synthesis-runtime}).
TMRX takes 31\% less time than TMRG, because it optimizes the original design
once and replicates the result, whereas TMRG synthesizes the large triplicated
design with its voters.

\section{Conclusion}
\label{sec:conclusion}

TMRX provides open-source, netlist-level \gls{tmr} insertion with mixed
per-module granularities, without source changes or synthesis constraints.
On four standalone modules, it masks all injected faults at area and
frequency costs comparable to TMRG in its most reliable configuration;
register-level \gls{tmr} leaves 8\% to 23\% unprotected.
On Croc, TMRX masks 90\% of faults that cause failures in the unprotected
design, with no residual failure in replicated logic.
Compared with TMRG, it needs a 5.4\% smaller die, loses 3.8\% of baseline
frequency instead of 9.8\%, and takes 31\% less synthesis time.
These results demonstrate configurable hardening of a complete \gls{soc}
in an open flow, with physical results comparable to RTL-level insertion
on standalone modules and better on the control-dominated Croc.

\section*{Acknowledgment}

This work has been supported in part by the ODE4EC-DIG project and by the Swiss State Secretariat for Education, Research, and Innovation (SERI) under the SwissChips initiative.

The ODE4EC-DIG project has received funding from Chips Joint Undertaking (Chips JU) under grant agreement No 101252715. The JU receives support from the European Union’s Horizon Europe research and innovation programme and Italy, France, Switzerland, Germany, Spain, Austria, Portugal, Sweden, Hungary, and Greece. 

\clearpage
\balance
\bibliographystyle{IEEEtran}
\bibliography{citations}

\end{document}